\documentclass[aps, prr, twocolumn, showpacs, a4paper, nofootinbib, superscriptaddress, floatfix]{revtex4-2}

\usepackage{graphicx}
\usepackage{dcolumn}
\usepackage{bm}
\usepackage{color, xcolor}
\usepackage{natbib}
\usepackage{amssymb,amsfonts,amsmath,mathtext,longtable,array}
\usepackage{appendix}
\usepackage{multirow}
\usepackage{svg}

\begin{document}

\title{ Anderson noise avalanche and sudden coherence destruction in photonic Su-Schrieffer-Heeger chains with random off-diagonal disorder}

\author{Maksim Antsukh}
\affiliation{B.I.Stepanov Institute of Physics, NAS of Belarus, Nezavisimosti ave. 68, 220072 Minsk, Belarus}

\author{Vladislav Stefanov}
\affiliation{Institute of Applied Physics, University of Bern, Sidlerstrasse 5, CH-3012 Bern, Switzerland}

\author{Andr\'{e} Stefanov}
\affiliation{Institute of Applied Physics, University of Bern, Sidlerstrasse 5, CH-3012 Bern, Switzerland}

\author{Dmitri Mogilevtsev}
\affiliation{B.I.Stepanov Institute of Physics, NAS of Belarus, Nezavisimosti ave. 68, 220072 Minsk, Belarus}

\begin{abstract}
Here we discuss manifestations of the photonic noise avalanche in Su-Schrieffer-Heeger chains with static off-diagonal stochastic disorder. We demonstrate that a photonic noise avalanche arises in both the short-time and the long-time regimes. We  predict a topology-dependent effect of sudden coherence destruction and appearance of topology-dependent field statistics. We also show that for sufficiently strong noise, when the topological localization is replaced with the Anderson localization, the long-time avalanche might occur withing the field localization region. This gives rise to a possibility of creating strongly super-bunched states.
\end{abstract}

\maketitle

\section{Introduction}
Su-Schrieffer-Heeger (SSH) model is a very basic instrument for studying and demonstrating topological effects \cite{PhysRevLett.42.1698}. This simple tight-binding chain is extensively discussed and is commonly used as a textbook example of topological concepts \cite{batra,Asboth2016}. However, there are still less studied and even unexplored  aspects of this famous model, in particular those connected to an interlay of the topological effects and disorder. For example, only recently has been demonstrated that strong chirality-preserving noise (i.e. random static  perturbation of interaction constants in the SSH chain) not only destroys topological localization, but is also able to induce topologically non-trivial Anderson localization \cite{PhysRevLett.102.136806,PhysRevLett.103.196805,doi:10.1126/science.aat3406}. 

Here we address a less studied subject of photon number statistics and interplay of noise and localization effects in the photonic version of the SSH model realizable, for example, as a 1D lattice of single-mode waveguides with next-neighbor coupling \cite{Longhi:13,lu2014,RevModPhys.91.015006}. We demonstrate that the static off-diagonal random disorder can lead to a number of novel features of field statistics.  Firstly, we discuss an influence of the lattice structure (i.e., staggering) on the photonic noise dynamics in the limit of small interaction time. In our recent work  \cite{ourav} we have predicted and discussed the phenomenon of the photonic noise avalanche for the SSH lattice in the absence of staggering arising for small interaction times. The essence of this phenomenon is in an exponential increase of the intensity noise (i.e., the respective width of the photon-number distribution) of a field in a waveguide (say, $j$-th waveguide) with the distance from the initially excited waveguide (say, the first waveguide), i.e. with increasing $j$, when the dynamics is averaged over realizations of the off-diagonal disorder. Here we show that staggering generally enhances the avalanche growth rate, but also leads to appearance of a step-like structure in the noise distribution: the photonic noise variance tends to increase much stronger between weakly coupled waveguides. 

For larger interaction time, there appears to be a topology-dependent effect of "sudden coherence destruction": after staying nearly the same for a certain time (defined by the  inverse value of the average interaction constant of SSH chain), the photon number noise statistics of a waveguide field might be rapidly transformed to quite different types of noise statistics. This effect strongly depends on a topological phase. We found that for a larger SSH chain asymmetry within the topological region of staggering angles the coherence might be unaffected at all, whereas for the trivial staggering angles the coherence jumps to super-thermal values. We show that such behavior of photonic noise can be retained to the asymptotically long interaction times. Small off-diagonal noise does not strongly perturb the topological localized state. However, for larger noise the Anderson localization occurs, which can significantly affect the noise statistics across the chain. 

One should note that the influence of interplay between the topological localization and the Anderson localization at long interaction times on the field statistics was not previously discussed. In this work we demonstrate how the sufficiently large noise and noise-induced Anderson localization can suppress topological localization and lead to quite similar noise statistics for both topological and non-trivial staggering angles. When such effect occurs, the long-time photonic noise avalanche can arise. 

Curiously, a possibility of long-time photonic noise avalanche was mostly overlooked in recent papers discussing  Anderson localization in 1D tight-binding single-mode waveguide chains both in the middle of the chain \cite{PhysRevA.82.053805,PhysRevA.105.023710,Majumder_2023} or near the edge \cite{Majumder_2023}. In our recent work \cite{ourav} considering the time-dependent off-diagonal disorder, the long-time photonic noise avalanche was also not captured. We demonstrated that time-dependent disorder leads to long-time super-bunched field statistics, i.e. to the photon number noise exceeding those for the thermal state ( i.e., to the values of the normalized second-order correlation function exceeding 2 \cite{Perina1991}). However, in this case it also leads to equilibration, i.e., to the same statistics in all the interacting waveguides. Up to our knowledge, the effect of strong photonic noise increase toward the edges of the region of the Anderson localization in the long-time limit was noticed first time (and not discussed since that) in the work \cite{2015NatPh..11..930K} in the high-disorder limit for both the diagonal and off-diagonal disorder in the topologically trivial tight-binding bosonic chain. 

Our key practical observation is that the noise avalanche can manifest within the region of the Anderson localization allowing one to obtain strong super-bunching in waveguide retaining a significant portion of the initial state energy (actually, it can be around ten percents or more, see Section V). To add, one actually needs quite modest number of disorder realizations for it. We have demonstrated that just with several dozen of different SSH chain realizations it is possible to reach a variance of the photonic number noise an order of magnitude larger than the thermal one. 

This opens a way to use the effect for devising simple and practical generators of super-bunched states of light. 
Such generators are in considerable demand nowadays. Super-bunched states exhibiting strong photon correlations  can be used in such advanced imaging modalities as "ghost" imaging \cite{PhysRevLett.94.063601,PhysRevLett.89.113601} and other kinds  of imaging relying on photonic correlations \cite{doi:10.1021/acsphotonics.2c00817}, and for super-resolving microscopy\cite{doi:10.1021/acsphotonics.2c00817,Picariello:25,9n6f-dv6c}. Generally, a variety of multi-photon nonlinear processes (such as multi-photon absorption, wave mixing, etc.) can be enhanced by implementing light with strong photon-number noise \cite{2013NaPho...7..973J,laiho2022measuring,PhysRevLett.119.223603}.
However, despite the methodological simplicity of generating classical thermal and super-thermal states (indeed, it is  essentially just sampling randomly coherent states), simple, inexpensive  and compact generators of such states with necessary correlation properties are actually lacking in the optical wavelength region \cite{Chizhevsky:24}.  This need is well attested by the continued use of such an old, simple and primitive set-up rotating ground-glass disk \cite{10.1119/1.1970023} (or a just a number of them for stronger bunching \cite{PhysRevA.95.053809}). Lack of super-bunched state generators even forces researcher to use involved set-ups able to produce quantum light just to obtain classical super-bunching (for a short review of the modern ways to generate strongly bunched light see, for example, the introductory part of the recent work \cite{Chizhevsky:24}).

We demonstrate here that strong practical super-bunching can be achieved with the SSH-based device is not much more involved than a rotating ground-glass disk.  

The outline of the paper is as follows. In Section II the bosonic version of the SSH model is presented and discussed together with the model of the off-diagonal noise. In Section III we consider short-time dynamics. Here we discuss specific features of the short-time photonic noise avalanche. In Section IV we discuss an appearance of  sudden destruction of coherence in the first waveguide and demonstrate its topology-dependent character. In Section V we consider interplay between topological and Anderson localizations for different noise, and demonstrate how the long-time photonic avalanche arises. In Section VI we discuss a possible practical device for super-bunched light generation using random light source and several dozen waveguide chains representing realizations of static off-diagonal disorder.

\section{Model}

\begin{figure*}[ht]
    \centering
     \begin{minipage}{0.39\textwidth}
        \begin{minipage}{1\textwidth}
        \centering
        \vspace{0.2cm}
        \includegraphics[width=1\linewidth]{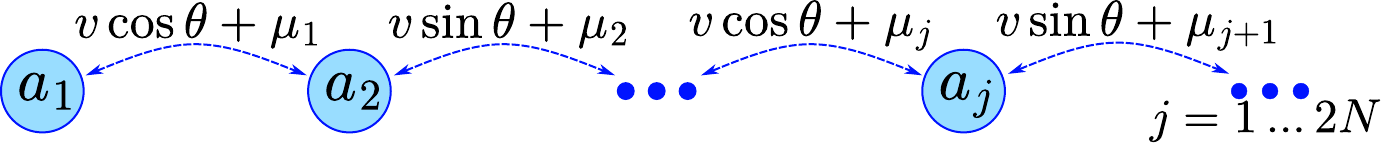}\\
        (a)
        \end{minipage}
        \begin{minipage}{1\textwidth}
        \vspace{0.5cm}        
        \centering
        \includegraphics[width=1\linewidth]{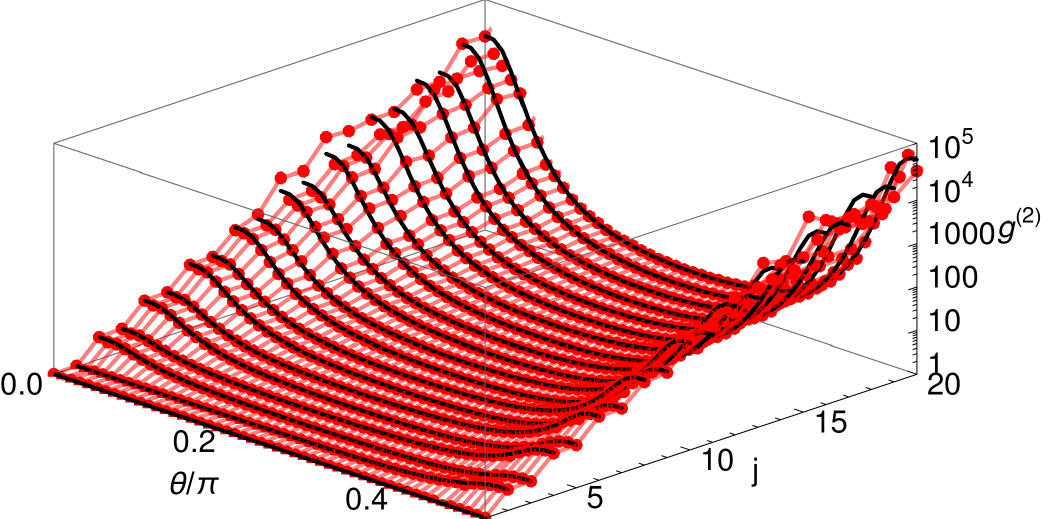}\\
        (b)
        \end{minipage}
    \end{minipage}
    \hfill
    \begin{minipage}{0.38\textwidth}
        \centering
        \includegraphics[width=1\linewidth]{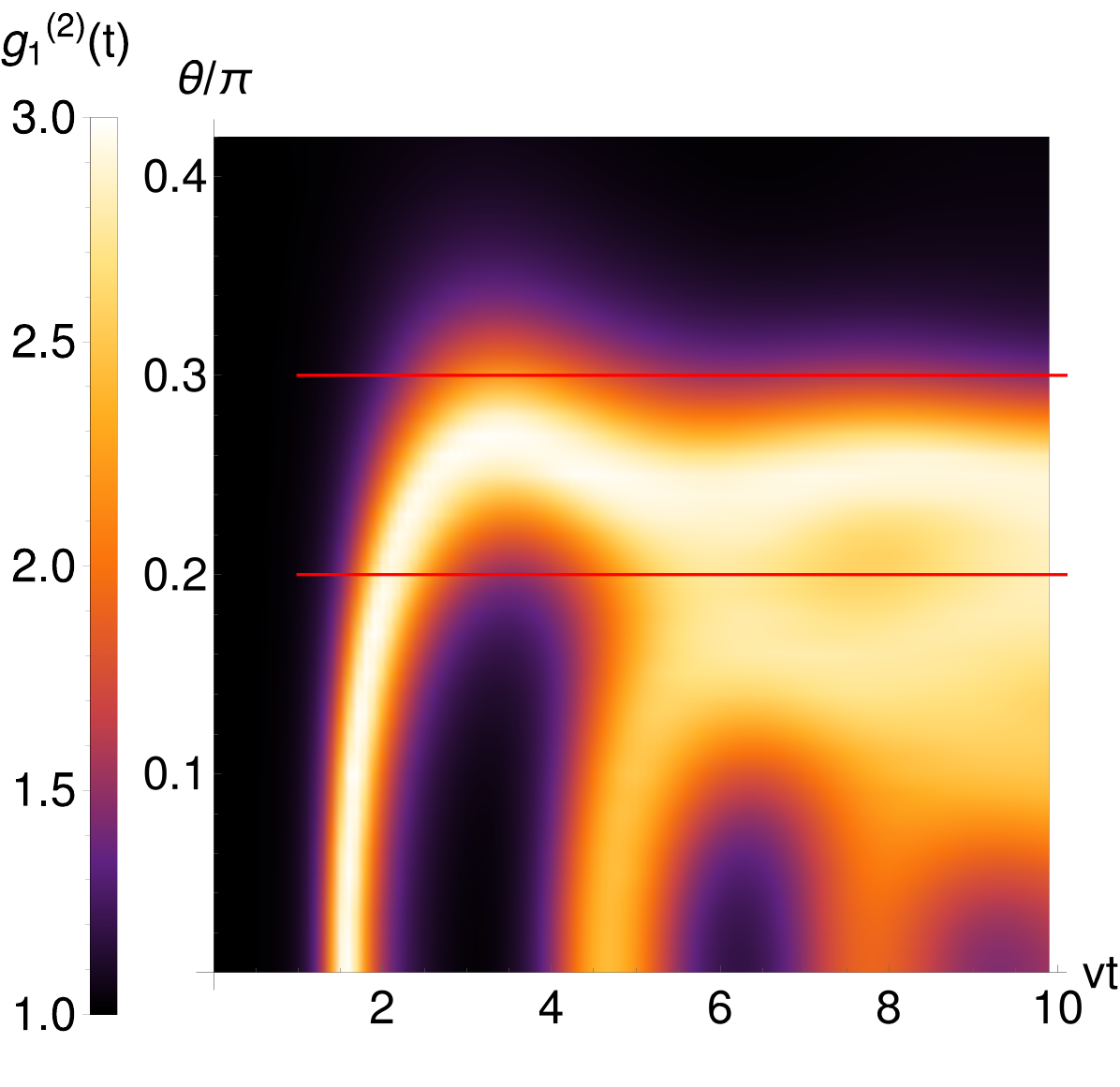}\\        
        (c)
    \end{minipage}
    \hfill
    \begin{minipage}{0.21\textwidth}
        \begin{minipage}{1\textwidth}
            \centering
            \includegraphics[width=1\linewidth]{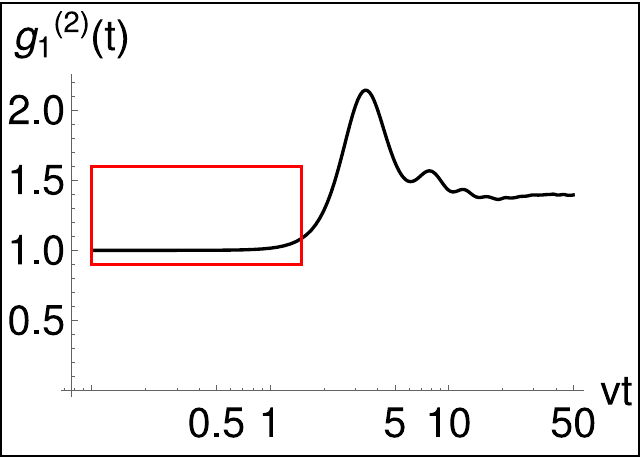}\\
            (d)
        \end{minipage}\hfill
        \begin{minipage}{1\textwidth}
            \centering
            \includegraphics[width=1\linewidth]{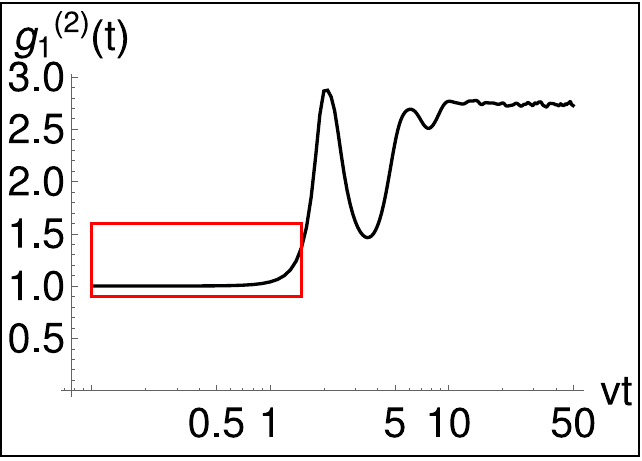}\\
            (e)
        \end{minipage}
    \end{minipage}
    \caption{ (a) The scheme of the SSH chain structure of $2N$ single-mode waveguides with the nearest-neighbor coupling described by Eqs.\eqref{heiseq}. (b) The normalized second-order correlation function $g^{(2)}(t)$ in dependence of the waveguide number $j$ and the staggering angle $\theta$ for the time-moment $vt=0.01$ and the noise with $\sigma=0.1v$ for the first 20 waveguides by simulation (red lines) and Eq.~\eqref{g2_limit} (black lines). (c) The normalized second-order correlation function $g^{(2)}(t)$ in dependence on the scaled propagation time $vt$ and for the noise with $\sigma=0.1v$ for the first waveguide. (d) This panel shows the topological case with the staggering angle $\theta=0.3\pi$; (e) this panel shows the trivial case with the staggering angle $\theta=0.2\pi$ (the red lines on panel (c) mark them at the 3D map). Red rectangles on the panels (d) and (e) highlight the evolution stage of decoherence death.  The amplitude of the initial coherent state in the first waveguide is $\alpha_1=1$, $2N=100$. Averaging was done over $10^6$ noise realizations for the panel (b) and $10^5$ for others.}
    \label{fig:initial}
\end{figure*}

The considered bosonic SSH model is a finite chain of next-neighbor coupled single-mode waveguides schematically depicted in Fig.~\ref{fig:initial}(a).  This model is described by the standard Hamiltonian $H=H_0+V$ consisting of the non-perturbed SSH Hamiltonian and the perturbation term describing static off-diagonal random disorder \cite{Asboth2016} (we set $\hbar\equiv 1$ in the following discussion):
\begin{eqnarray}
H=\sum\limits_{j=1}^{2N-1} \left(\left(v_j+|\mu_j|\right)a^{\dagger}_ja_{j+1}+\left(v^*_j+|\mu_j|\right)a^{\dagger}_{j+1}a_j\right),
\label{ham0}
\end{eqnarray}
with $a^{\dagger}_j$ and $a_j$ being bosonic creation and annihilation operators for the $j$-th mode of the chain; $v_j$ are the interaction constants that are taken to have a standard form for the SSH model $v_{2n-1}=v\cos{\theta}$,  $v_{2n}=v\sin{\theta}$, with $n=\overline{1,N}$, where $\theta$ is the staggering angle. The value of this angle defines the existence of topological edge states. Here we consider only the static off-diagonal random disorder preserving chirality. Thus, the random perturbations we take as described by $\mu_j$ are random zero-mean classical variables with $\langle \mu_j\rangle_c=0$, where $\langle\ldots \rangle_c$ denotes classical averaging over noise realizations. For simplicity sake, we take the noises $\mu_j$ to be real and normally distributed with $ \langle \mu_j\mu_k\rangle_c=\sigma^2\delta_{jk}$, where $\sigma^2$ is the variance of the noise taken to be equal for all the noises.

For any particular (say, $k$-th) realization of noises, $\mu_j=\mu_j^{(k)}$,  the {Hamiltonian} \eqref{ham0} leads to the following system of {$2N-1$} equations for the annihilation operators 
\begin{multline}
   i\frac{d}{dt}a_j(t)=\left(v_j+|\mu^{(k)}_j|\right)a_{j+1}(t)+\\+\left(v_{j-1}+|\mu^{(k)}_{j-1}|\right)a_{j-1}(t),
 \label{heiseq}    
\end{multline}
where $t$ is taken as the propagation time along the chain, and one should assume $v_l,\mu_l^{(k)}\equiv 0$ for $l<1$ and $l>2N-1$. 
The solution of the system \eqref{heiseq} can be written as
\begin{equation}
a_j(t)=\sum\limits_{j=1}^{2N-1} U_{jk}(t)a_k(0),
    \label{sol1}
\end{equation}
where elements of the unitary evolution matrix $U_{jk}(t)$ depend on random variables.

The mean number of photons in the $j$-th waveguide  $n_j(t)$ and the normally ordered second-order correlation function $G^{(2)}_j(t)$ in this waveguide, 
\begin{eqnarray}
\label{nj}
n_j(t)=\left\langle\langle a_j^\dagger(t)a_j(t)\rangle\right\rangle_c,\\
\nonumber
G^{(2)}_j(t)=\left\langle\langle a_j^\dagger(t)a_j^\dagger(t)a_j(t)a_j(t)\rangle\right\rangle_c,
\end{eqnarray}
are taken as the quantum expected value over the initial state of the waveguide chain  (denoted as $\langle\ldots\rangle$), and an average over the realizations of the off-diagonal noise. If not claimed otherwise, in this work we always take that the initial state of the chain is the coherent state in the first waveguide (i.e., the one corresponding to $j=1$ in Eq.(\ref{ham0})) and the vacuum states in all the other waveguides. 

The photonic number noise the $j$-th waveguide  is characterized by the normalized second-order correlation function \cite{Perina2001Coherence}:
\begin{eqnarray}
g^{(2)}_j(t)=\frac{G^{(2)}_j(t)}{n_j^2(t)}.\label{g2j}
\end{eqnarray}
For the classical coherent state in the $j$-th waveguide at the moment $t$ one  has $g^{(2)}_j(t)=1$. For the thermal state one has $g^{(2)}_j(t)=2$. The states with $g^{(2)}_j(t)>2$ are called super-bunched. 

\section{Short time dynamics}

Let us discuss how the features of the considered SSH chain, namely, the staggering, affect a short-time dynamics and appearance of the photonic noise avalanche. 
The phenomenon of the photonic noise avalanche for short interaction times (i.e., those corresponding to $\max{\{vt, \sigma t\}}\ll 1 $) was discussed in Ref.~\cite{ourav} for the topologically trivial case $\theta=\pi/4$. In that work a different model of the  disorder was considered, namely, a dynamic (longitudinal) disorder, when the noises $\mu_j$ in the Hamiltonian (\ref{ham0}) are time-dependent and are also of the short correlation time (the consideration was centered around the narrowly time-correlated noise allowing for the master-equation approach). Such a longitudinal disorder can strongly affect Anderson localization, and can even be a "grinder" asymptotically equalizing both modal populations and photonic noise \cite{PhysRevLett.118.070402, Mafi:15, doi:10.1126/science.aah6822} .  

However, for short dynamic times $\max{\{vt, \sigma t\}}\ll 1 $, the photonic noise avalanche develops in a quite similar way to the one described in Ref.\cite{ourav}. The framework for assessing the avalanche rate remains applicable and provides us with the following simple estimate
\begin{eqnarray}\label{g2_limit}
 g_{j+1}^{(2)}(t)\approx \left\{
 \begin{array}{  r   l }
    \Lambda[\cos\theta]^{\frac{j}{2}} \Lambda[\sin\theta]^{\frac{j}{2}}, &    \text{j is even,}    \\
     \Lambda[\cos\theta]^{\frac{(j+1)}{2}} \Lambda[\sin\theta]^{\frac{(j-1)}{2}}, &    \text{j is odd,}
  \end{array}
  \right.
\end{eqnarray}
with the rate $\Lambda[x]$ depending on the staggering angle and the ration between the interaction constant and
the standard noise deviation:
\begin{eqnarray}\label{lambda}
\Lambda[x]=\left(1+2 \left(\sigma/v\right)^2 \frac{2x^2+(\sigma/v)^2  }
    {\left(x^2+\left(\sigma/v\right)^2\right)^2}\right).
\end{eqnarray}

In Fig.~\ref{fig:initial}(b) one can see a typical avalanche behavior of the intensity noise in the considered SSH chain of $2N=100$ waveguides for the time moment corresponding to $vt=0.01$, for moderate noise with $\sigma=0.1v$ and different staggering angles. 
An exponential increase of the noise as a function of the distance from the first excited waveguide can be clearly observed. It is also evident that the staggering angle influences the rate of this exponential growth according to Eq. \eqref{g2_limit}.  The general character of the noise variance dependence on the staggering angle seems more or less similar notwithstanding the topological or trivial character of the staggering. The growth rate increases with the distance from $\theta=\pi/4$. However, a curious effect of large staggering is also clearly observed. For the strongly connected waveguides the values of $g^{(2)}$ remain quite close. The photonic noise increases strongly between weakly coupled waveguides.

In addition, convergence of the numerical results to the analytic solution strongly depends on the staggering angle. Here it should also be mentioned that the noise avalanche can be quenched by an additional single-photon excitation placed in a waveguide close to the first one \cite{ourav}.  

\section{Topology and sudden destruction of coherence}

Fig.~\ref{fig:initial}(b) shows another curious feature of short-time dynamics: a tendency to preserve  coherence in the first waveguide for both the trivial and topological staggering angles. Here we demonstrate that this coherent preservation can be robust and carried on to intermediate interaction times (i.e., to $vT\sim 1$) and even further upon subsequent rapid destruction. However, it can also be rather  quickly destroyed when reaching times $vT\sim 1$. We show that for fixed noise preservation or destruction of coherence does depend on the staggering angle and is defined by the presence of the topological localized edge state. 

In a number of recent works considering an equally coupled SSH lattice (i.e., for $\theta=\pi/4$)  it was shown that the so-called "photonic thermalization gap" appears  for the initial excitation in the middle of the photonic SSH lattice \cite{2015NatPh..11..930K,PhysRevLett.122.013903,EsatKondakci:16,Kondakci2016LatticeTD}.  At times $vt\sim 1$  the second-order normalized correlation function statistics in the initially excited waveguide tend to go quickly to super-thermal values and stay there never reaching the values $1\leq g^{(2)}< 2$. 

Nevertheless, for the initial excitation at the edge of the chain, photonic noise behaves in a starkly different way.  This situation is illustrated in Fig.~\ref{fig:initial}(c,d,e). First, as shown in Fig.~\ref{fig:initial}(c), the manifestation of the "thermalization gap" dynamics described above occurs only near the $\theta\approx \pi/4$. In this rather narrow region $g^{(2)}_1(t)$ tend to jump to the values above $2$ and stay there. For diminishing staggering angles in the trivial region, one observes an increase of the transitionary oscillating interval even for $vt\gg 1$.  
 
In the topological phase ($\theta>\pi/4$) there is no "thermalization gap". Near the border angle value $\theta=\pi/4$, $g^{(2)}_1(t)$ still suffers a sudden increase. However, its rate is considerably smaller than for the trivial angels $\theta$, and with an increase of time $g^{(2)}_1(t)$ tends to sub-thermal values, see Fig.~\ref{fig:initial}(d). As $\theta$ increases further, the jump at $vt\sim1$ tends to smooth out, the coherence suffers only rather small perturbation. In other words, in the topological phase coherence tends to be preserved, whereas topological triviality leads to rapid coherence decay.

\begin{figure}[ht]
    \centering
         \centering
        \includegraphics[width=1\linewidth]{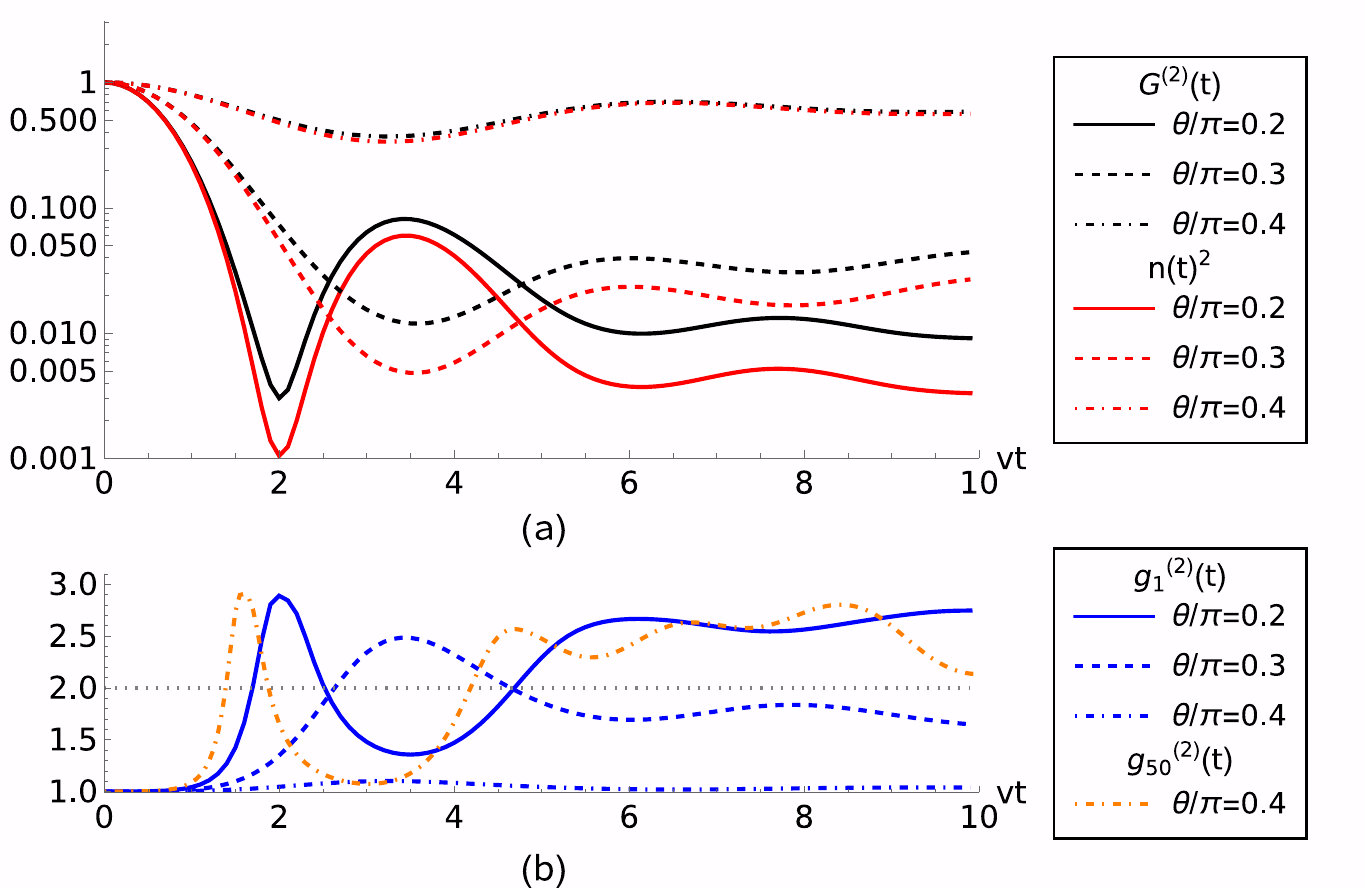}
\caption{(a) Time evolution of the squared intensity $n(t)^2$ (red lines) and the second-order correlation function $G^{(2)}(t)$ (black lines), shown on a logarithmic scale; (b) and the normalized second-order correlation function $g^{(2)}(t)$ (blue lines) in the first waveguide for an initially excited first waveguide at different staggering angles. The gray dotted line indicates the threshold $g^{(2)}=2$. The normalized second-order correlation function $g_{50}^{(2)}(t)$ for an initially excited waveguide at the fiftieth waveguide is shown by the orange dot-dashed line for $\theta/\pi=0.4$. For all panels, $\sigma/v=0.1$, $2N=100$, and the results are averaged over $10^6$ noise realizations.}
    \label{fig:scd}
\end{figure}

The connection between the presence of a topologically localized state and the suppression of coherence destruction can be clearly demonstrated by the solution (\ref{sol1}). In general, the unitary evolution matrix $U_{11}(t)$ can be represented in the following form:
\begin{equation}
U_{11}(t)=W_{11}\exp\{-i\lambda_1t\}+\sum\limits_{j=2}^{2N-1}W_{1j}\exp\{-i\lambda_jt\}
\label{u1}    
\end{equation}
where $W_{1j}$ are components of the $j$-th eigenvector of the system (\ref{heiseq}) for a given noise realization corresponding to the first waveguide, and $\lambda_j$ is the $j$-th eigenvalue. For a large staggering angle the topological state is strongly localized near the edge of the SSH chain and is almost not affected by the noise, which means that the first waveguide component corresponding to the localized state is much larger than all the others:
\begin{equation}
|W_{11}|\gg |W_{1j}|, \quad \forall j>1. 
\label{u2}
\end{equation}

Actually, the dynamics described by Eqs.(\ref{u1},\ref{u2}) formally is quite similar to fractional (or "frozen") steady-state decay of the upper-state atomic population appearing in photonic crystals, when the transition frequency of the atom is close to the edge of the photonic-band gap \cite{Kofman01021994,PhysRevA.50.1764}. Here, it can be mentioned that the problem of the edge state dynamics described by the system (\ref{heiseq}) is unitary equivalent to the problem of the modal population decay into a reservoir of modes \cite{Mogilevtsev_2010}. 

So, for a strong localization, both the values of $W_{11}$ and $\lambda_1$ are weakly affected by noise. Thus,  one obtains
\begin{equation}
n_1(t)\approx |\alpha_1|^2(|W_{11}|^2+o(t)), 
\label{u3}
\end{equation}
and $G^{(2)}_1(t)\approx(n_1(t))^2$. The situation depicted by Eq.~\eqref{u3} can be seen in Fig.~\ref{fig:scd}~(a), where the dynamics of $n(t)^2$ (red dot-dashed line) and $G^{(2)}_1(t)$ (black dot-dashed line) for $\theta=0.4\pi$ is shown in log scale. When the staggering angle approaches $\pi/4$, the localized state spreads and the relation \eqref{u2} begins to break down (see Fig.~\ref{fig:scd}~(a) for $\theta=0.3\pi$). In the absence of the localized state, the initial state spreads along the chain; the population of the first waveguide becomes small and noised (see Fig.~\ref{fig:scd}~(a) for $\theta=0.2\pi$). 

Another argument in favor of the intrinsically topological character of the sudden coherence destruction is its behavior for the initial excitation in the center of the chain (similarly as it was placed in Ref.\cite{2015NatPh..11..930K}). This situation is illustrated in Fig.~\ref{fig:scd}~(b) showing the dynamics of $g^{(2)}_{50}(t)$ for the initially excited waveguide in the fiftieth of the chain (orange dot-dashed line). Even for the staggering angle $\theta=0.4\pi$ corresponding to the presence of a strongly localized state at the edge, the coherence of the initially excited waveguide suffers a sudden destruction; noise evolves toward super-thermal statistics. And worth mentioning that, whereas this behavior looks like an intuitive and natural consequence of having topological localized state only at the chain edges, topological behavior can be recovered by introducing defects such as an additional mode/atom interacting with the chain in the middle of it (see Ref. \cite{doi:10.1126/sciadv.aaw0297}). 

\begin{figure*}[ht]
    \centering
 \begin{minipage}{0.49\textwidth}
        \begin{minipage}{0.1\textwidth}
            \vspace{-4cm}
            (a)
        \end{minipage}\hfill
        \begin{minipage}{0.9\textwidth}
           \centering
            \includegraphics[width=1\linewidth]{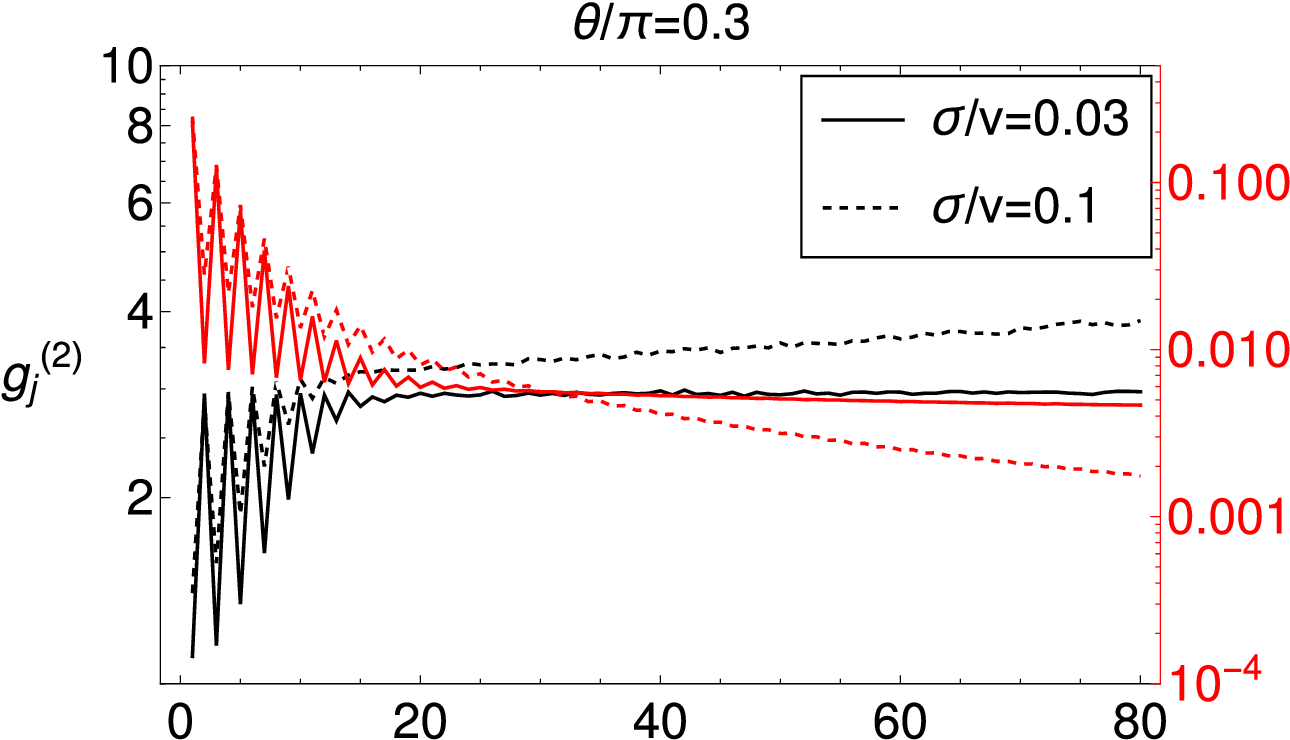}
        \end{minipage}\hfill
        \begin{minipage}{0.1\textwidth}
            \vspace{-4cm}
            (b)
        \end{minipage}\hfill
        \begin{minipage}{0.9\textwidth}
           \centering
            \includegraphics[width=1\linewidth]{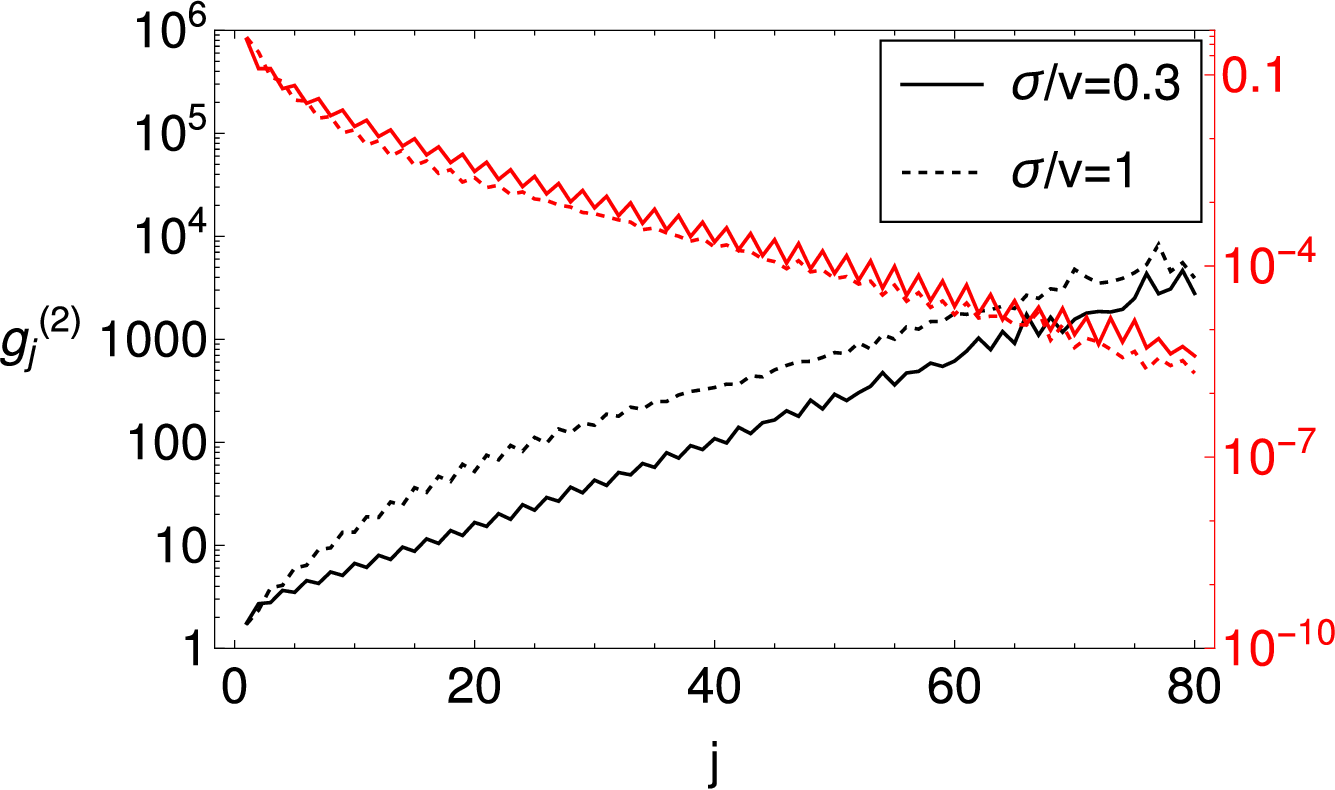}
       \end{minipage}
    \end{minipage}
    \hfill
    \begin{minipage}{0.49\textwidth}
        \begin{minipage}{0.1\textwidth}
            \vspace{-4cm}
            (c)
        \end{minipage}\hfill
        \begin{minipage}{0.9\textwidth}
            \centering
            \includegraphics[width=1\linewidth]{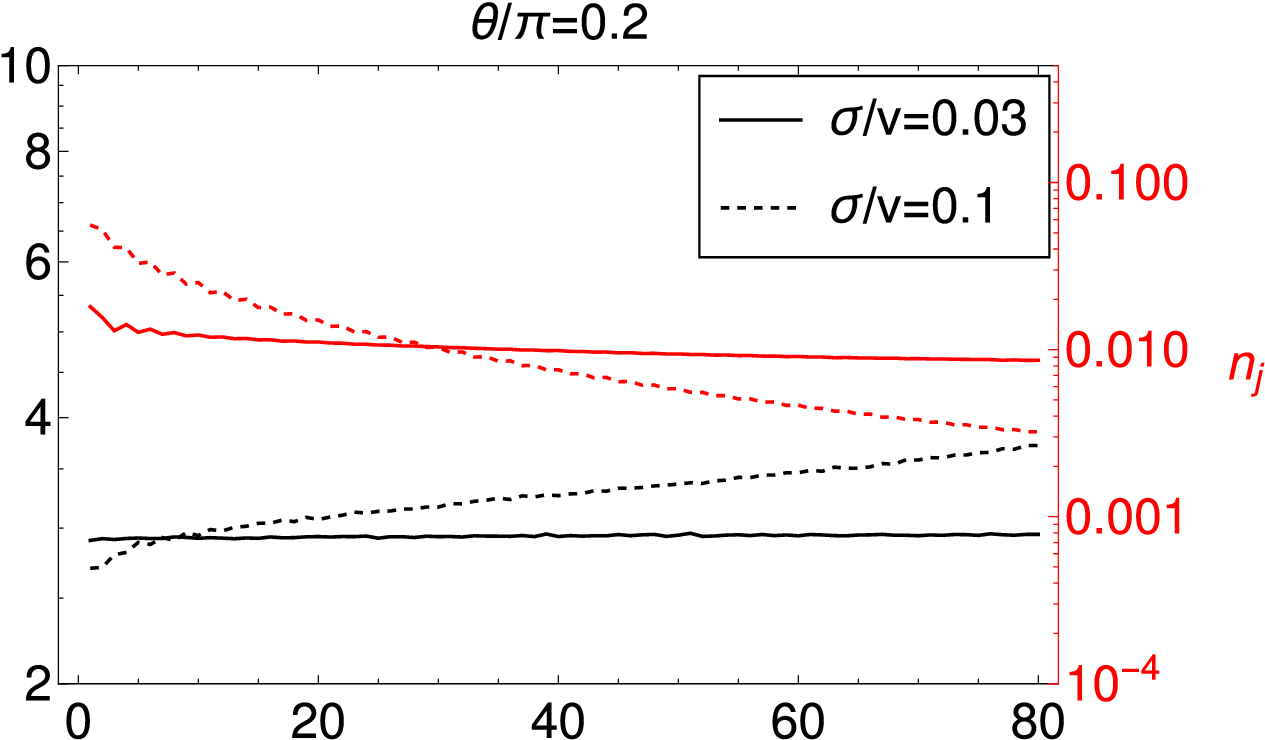}
            \end{minipage}\hfill
        \begin{minipage}{0.1\textwidth}
            \vspace{-4cm}
            (d)
        \end{minipage}\hfill
        \begin{minipage}{0.9\textwidth}
            \centering
            \includegraphics[width=1\linewidth]{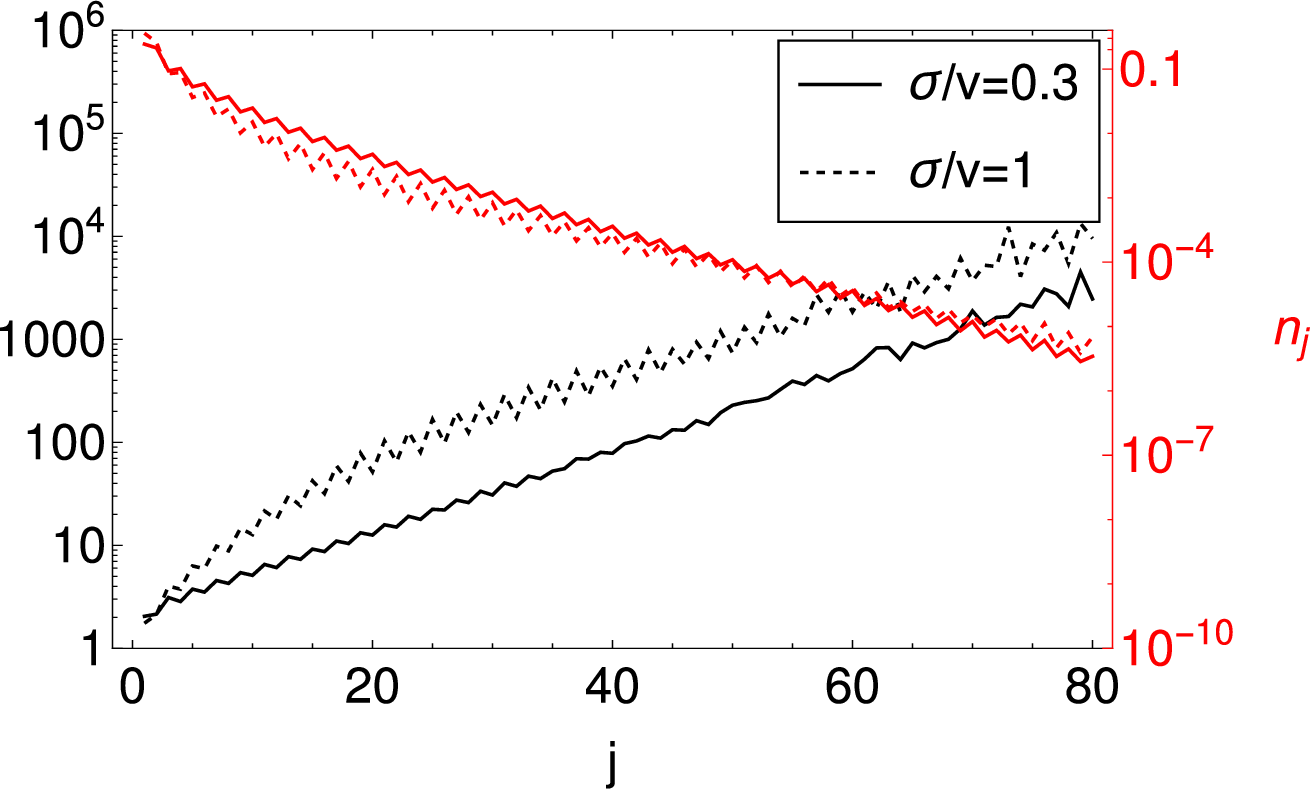}
       \end{minipage}
    \end{minipage}
    \caption{The normalized correlation functions $g^{(2)}_j$ (black lines) and the distribution of the average photon numbers $n$ (red lines) cross the SSH chain in at $vt=1000$. Panels (a) and (b) show the non-topologically trivial case with the staggering angle $\theta=0.3\pi$, while panels (c) and (d) show the topological trivial case with the staggering angle $\theta=0.2\pi$.
    The SSH chain is composed from $2N=100$ waveguides, the initial state is $\langle\alpha_1\rangle_s=1$. Averaging was done over $M=10^6$ noise realizations. }
    \label{fig:g2_st}
\end{figure*}

\section{Long time dynamics}

Now let us discuss how the photonic noise avalanche arises for long propagation times, i.e., for $vt\gg 1$.   Here we also consider the case where only the first waveguide is initially excited in the coherent state, and other waveguides are initially in the vacuum state. The most typical and well-known feature of the SSH chain is the presence of  protected localized edge states for the topologically non-trivial values of the staggering angle, i.e. $\theta>\pi/4$  \cite{PhysRevLett.42.1698,batra,Asboth2016}. 
Topological protection means that the basic features of the state persist and are fairly stable with respect to the small chirality-preserving disorder (for our case, it corresponds to $\sigma\ll \min{v_n}$). In Fig.~\ref{fig:g2_st}(a,b) a distribution of the average number of photons over waveguides at $vt=1000$ for the angle $\theta=0.3\pi$ illustrates this fact (red lines in panel (a)). Provided that the noise remains sufficiently small, even changing its value several times does not change the localized state; for instance, in Fig.~\ref{fig:g2_st}(a) a solid line corresponds to $\sigma=0.03v$ and the dashed line corresponds to $\sigma=0.1v$. 

The same stability is translated into the behavior of $g^{(2)}_j$ shown in  Fig.~\ref{fig:g2_st}(a). The binary oscillating structure of the localized state is preserved in a somewhat reversed way in values of $g^{(2)}_j$: in the region of localization, the modes retaining larger parts of the field show lower photon-number noise. Outside of the localization region $g^{(2)}_j$ remains near the super-bunched value 3. Interesting, that this value was obtained in the limit of large $N$ for $t\rightarrow\infty$  for both the longitudinal disorder \cite{ourav} and in the absence of it \cite{2015NatPh..11..930K}. It was also pointed out in Ref. \cite{ourav} that this value depends on the character of noise; for instance, for the complex circular noise instead of the real one considered here, the asymptotic value is 2. Worth mentioning that, despite not considering topologically protected localized states, a connection between the photon-number noise and the topological features of the chain structure was noticed in the work \cite{Kondakci2016LatticeTD}. For the trivial case $\theta\le\pi/4$ the field asymptotically spreads through the chain also rather independently of the noise value (see the red lines in the inset of Fig.~\ref{fig:g2_st}(c)). The noise is also equalized across the waveguides, fluctuating near $g^{(2)}_j=3$. 

For larger noise, i.e., when one has $\sigma\sim \min{v_n}$ the general picture is drastically different. It can be seen in Fig.~\ref{fig:g2_st}(c) that already for $\sigma=0.1v$ average modal populations $n_j$ for the trivial staggering angle $\theta=0.2\pi$ demonstrates  localization near the edge. It is actually a manifestation  of the Anderson localizations, which becomes noticeable when the Anderson localization length becomes comparable to the topological localization  length (notice that for a sufficiently long SSH chain, an arbitrarily small disorder causes the Anderson localization \cite{Delyon_1983,10.1143/PTPS.53.77}). The onset of Anderson localization also leads to smearing of the binary structure typical for the topologically localized state (see the solid line in Fig.~\ref{fig:g2_st}(a) corresponding to the staggering angle $\theta=0.3\pi$). However, when the Anderson localization length remains much larger than  the topological localization length, the photonic noise does not change much within the region of the topological localization (see $g^{(2)}_j$ distribution across the chain in Fig.~\ref{fig:g2_st}(b)). 

For such a large noise that the Anderson localization length becomes close to the topological localization length, all the topological features are virtually obliterated; both $n_j$ and $g^{(2)}_j$ distributions look similar for trivial and topological staggering. The dashed and dash-dotted lines in Fig.~\ref{fig:g2_st}(b,d) show the average number of photons distribution across the SSH chain for the noise dominating the unitary coupling (in particular, for $\sigma=v$ and the staggering angles $\theta=0.3\pi, 0.2\pi$). The photonic intensity noise increases sharply with the  distance from the initially excited waveguide. Remarkably, this growth occurs already within the region of the field localization. This means that, in contrast with the short-time noise avalanche, a considerable portion of the field still remains in the waveguides with high values of super-bunching. Remarkably, further increase of the noise does not lead to more confined localization. 

\begin{figure}[ht]
    \centering
     \begin{minipage}{0.45\textwidth}  
        \begin{minipage}{1\textwidth}
         (a)
        \centering
        \includegraphics[width=1\linewidth]{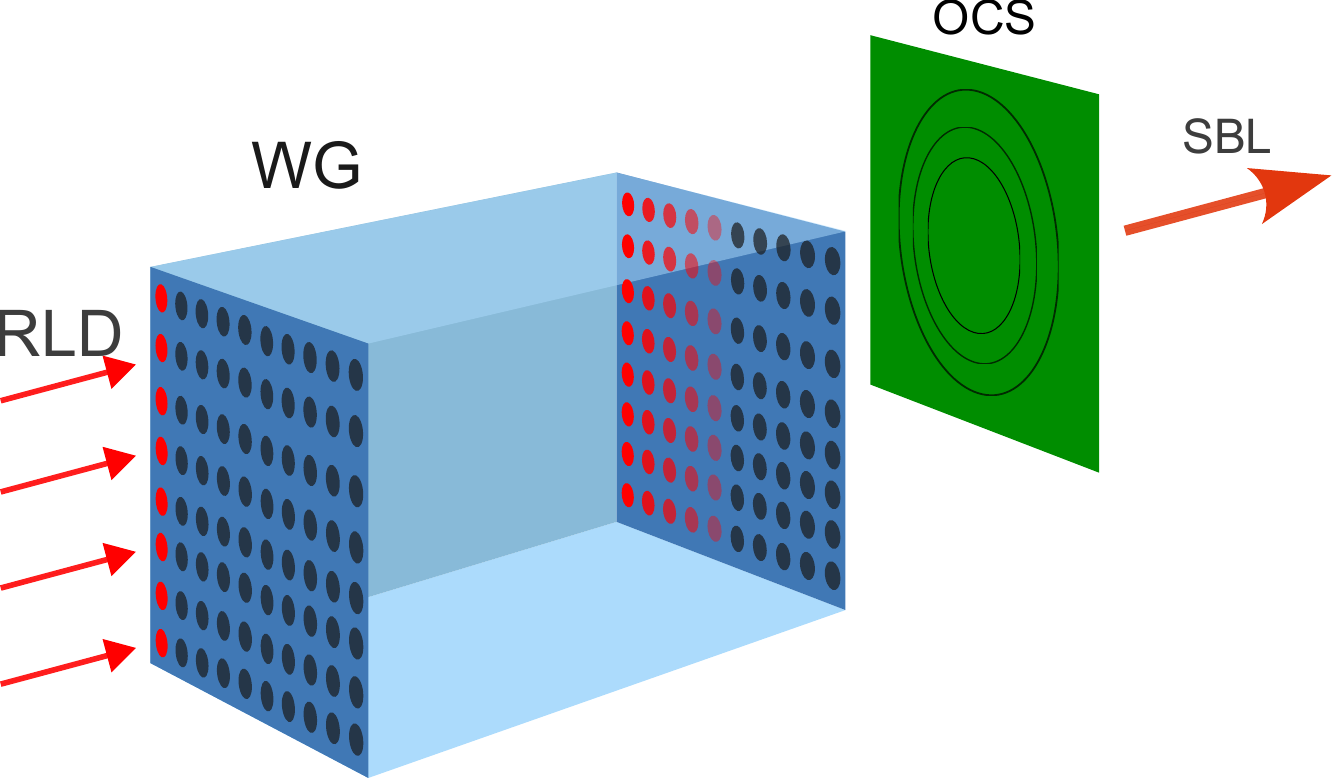}\\        
        \end{minipage}
        \begin{minipage}{1\textwidth}
          (b)   
        \centering
        \includegraphics[width=1\linewidth]{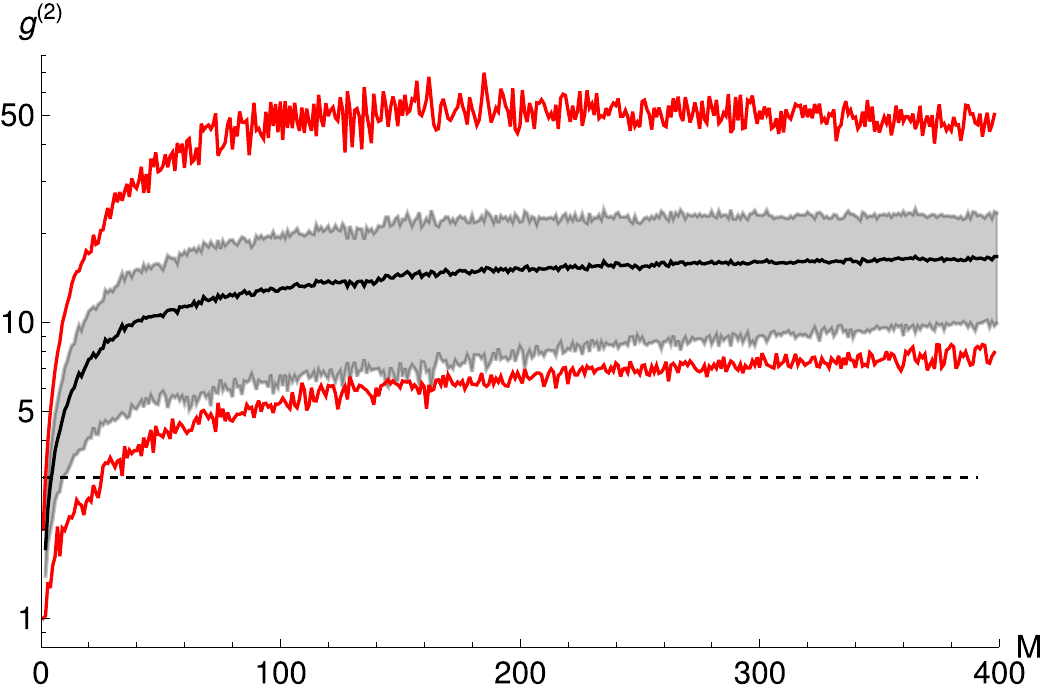}\\
        \end{minipage}
    \end{minipage}
    \hfill
    
    \caption{(a) The simplest multi-source scheme of the noiser. RLD  are the random laser diodes or random light inputs; WG is the set of waveguide chains; OCS is an optical collecting system and SBL is the collected super-bunched light. (b) The normalized second order correlation function $g^{(2)}_5$ of the fifth waveguide is obtained using the Anderson noiser. The average value of $g^{(2)}_5$ (black line), together with its standard deviation (gray area), is shown as a function of the number of realizations $M$ used for averaging the output from the fifth waveguide, based on a sample of 200 datasets. The red lines indicate the minimum and maximum values obtained, while the black dashed line corresponds to the low-perturbation value $g^{(2)} = 3$. Parameters:  $2N = 100$,  $\theta = 0.3\pi$, $\sigma = v$,  $vt = 1000$, $\langle\alpha_1\rangle_s=0$, and the variance of the $\alpha_1$ distribution is $\sigma_{\alpha}^2 = 100$.}
    \label{fig:noiser}
\end{figure}

\section{Anderson noiser}

The possibility of achieving large classical super-bunching in the region of field localization can be used to generate strongly super-bunched states from coherent inputs. The results shown in Fig.~\ref{fig:g2_st} suggest a number of practical routes toward realizing a ``noiser''. 

These routes can be separated in two basic groups by approaches used for inducing disorder. One can either implement a single set of wavegudes but  with a possibility to vary inter-waveguide interaction, or take a predefined sufficiently large sample of waveguide sets and randomly excite them. 

A typical representative of the first group can be imagined as an on-chip device for generating super-bunched light by combining integrated photonic circuits (see, for example, the review \cite{bogaerts2020programmable}) with high-speed modulation. Such modulation of coupling constants between the waveguides would allow one to prepare different realizations of the off-diagonal disorder in a one SSH waveguide system and obtain super-bunched light in a well-defined spatial mode at the output of a particular waveguide. However, fast and strong modulation might also lead to diagonal errors (i.e. nonlinearities leading to frequency shifts) and even to breaking the weak-coupling  approximation underlying applicability of Ham.(\ref{ham0}). 

The second group gives one  a much simpler, though not as universal as programmable photonic circuits, practical way to implement the “noise” effect based on the Anderson localization. This SSH "noiser" can be completely passive but with randomized inputs. It can consist of a fixed set of randomly off-diagonally disordered SSH chains realization and stochastic illumination arrangement. 
As a result, by exciting the first waveguide of a chain randomly chosen from the set and extracting signals from specific waveguides, one can obtain a time-varying random output field that realizes a super-bunched state. This scheme is shown in Fig.~\ref{fig:noiser}(a). It consists of the number of SSH chain realizations  written as a set of waveguide arrays in a slab of glass (denoted WG in Fig.~\ref{fig:noiser}(a)), a set of laser diodes connected to the first waveguide of each realized random input (RLD), and the light-collecting optical system (OCS). Input amplitudes $\alpha_1$ can also be random to further enhance bunching (a standard approach in the generation of super-bunched light \cite{PhysRevA.95.053809}). 

Additionally, for the second group one can also image even simpler set-up with just one multi-mode laser with random mode switching exciting first waveguides of suitably positioned sets of SSH chains (such a laser can be, for example, a semiconductor laser with chaotic dynamics\cite{Adachihara:93,Li:14,doi:10.1073/pnas.1419672112}).

Of course, to realize the schemes described above, it is crucial to minimize the number of realizations. One needs  to know how many SSH chain realizations should be produced to reach a required $g^{(2)}$ value. So, we have performed an analysis of the reachable values $g^{(2)}$ in dependence on the number of realizations.  The results of this procedure are shown in Fig.~\ref{fig:noiser}(b) for the fifth waveguide of a $2N = 100$ waveguide chain for the topologically nontrivial case with staggering angle $\theta = 0.3\pi$ and disorder strength $\sigma = v$ at time $vt = 1000$. 

It is clearly seen that even a set of approximately 30 random realizations is sufficient to reach $g^{(2)}>3$ in the worst case (the lower red line in Fig.~\ref{fig:noiser}, corresponding to the minimum values of $g^{(2)}_5$). Moreover, a suitable choice of realizations can yield values as high as $g^{(2)}>20$ (the upper red line corresponds to the maximum values of $g^{(2)}_5$). Since the selected waveguide is in the Anderson localization range (see Fig.~\ref{fig:g2_st}(b)), the intensity remains relatively high, on the order of 10\% (without including the projection losses of OCS) of that in the first waveguide.

\section{Conclusions}

We described a number of effects that stem from static off-diagonal disorder in bosonic SSH chains. We have described how staggering affects short-time photonic noise avalanche leading to strong noise increase between the weakly coupled waveguides.  We have predicted a topologically-dependent effect of sudden coherence destruction, and demonstrated that coherence survival in the initially excited waveguide is closely connected with existence of a topological edge-localized state. 

We have studied manifestation of a long-time photonic noise avalanche effect occurring in the regime of a sufficiently large off-diagonal disorder, when the Anderson localization length becomes comparable with the topological localization length. Also, we have demonstrated that the long-time photonic noise avalanche in the Anderson localization regime can be useful for creating a generator of super-thermal states of light. We discussed possible practical realization of such an "Anderson noiser", and demonstrated that quite strong super-bunching (in fact, an order of magnitude greater than thermal) can be achieved with just a few dozen realizations of SSH chains.

\section*{Acknowledgments}
M.A. acknowledges a partial financial support from The Belarusian Republican Foundation for Fundamental Research (BRFFR) grant F26RNF-169. D.M. acknowledges a partial financial support from The Belarusian Republican Foundation for Fundamental Research (BRFFR) grant F26BA-001.
V.S. and A.S. acknowledge financial support from the Swiss National Science Foundation (SNSF) grants No. 200021\_212872 and IZCO-0-240509.

\section*{Data availability}
Data supporting the findings of this study are openly available in the Bern Open Research Information System (BORIS) at https://doi.org/10.48620/97508

\bibliography{topnoise}

\end{document}